\documentclass[a4paper,twoside]{article}
\usepackage[T1]{fontenc}
\usepackage[utf8]{inputenc}
\usepackage[american]{babel}
\usepackage{epsfig,calc,amssymb,amstext,amsmath,amsthm,multicol,pslatex,apalike}
\usepackage{algorithm2e,booktabs,graphicx}
\usepackage{tikz}
\usetikzlibrary{arrows.meta,positioning}
\usepackage[bottom]{footmisc}
\usepackage[hidelinks]{hyperref}
\usepackage{SCITEPRESS}
\begin{document}
\title{Learned Feature Insertion for Quantum Circuits}
\author{Cecilia Silva da Costa Botelho}
\abstract{A classical multilayer perceptron (MLP) was trained across synthetic classification tasks to propose quantum data encoding circuits. At each step, the MLP used feature descriptors and a summary of the partial circuit to sample an unused feature, an encoding block, a placement, and discrete rotation weights. Class probabilities were obtained from a calibrated quantum readout. On 16 tasks with signal, the learned policy reduced evaluation binary cross-entropy (BCE) by 0.0246 relative to random construction. Both methods used four qubits, a budget of 16 logical operations, and 16 complete proposals per task. With a single proposal, BCE was reduced by 0.0193 (95\% confidence interval [0.0050, 0.0368]). The trained policy also achieved lower loss than the untrained policy and the control with permuted feature descriptors. Training on a larger, more varied set of tasks reduced BCE relative to the earlier policy by 0.0052 on 36 tasks within the training conditions and by 0.0065 on 60 tasks with prescribed shifts within the same generating library. On the sixty shifted tasks, the learned policy achieved a BCE 0.0309 lower than random construction with one proposal (95\% confidence interval [0.0204, 0.0423]). All evaluations were performed in ideal statevector simulation.}
\onecolumn\maketitle\normalsize\setcounter{footnote}{0}\vfill
\section{INTRODUCTION}
\noindent
The choice of data encoding helps determine which functions a quantum classifier can represent~\cite{schuld}. Several features can be encoded sequentially on the same register~\cite{perez}. Because encoding blocks need not commute, their order can change the circuit response. Circuit construction therefore involves choosing which features to encode and deciding where and in what order to apply their blocks within the operation budget.

In Q-FLAIR, candidate insertions are assessed through analytic reconstruction of the circuit response~\cite{qflair}. This search is repeated for each dataset. A construction policy is trained across classification tasks and reused on new tasks. The approach builds on methods for learning to optimize~\cite{bengio} and on classical policies for quantum circuit design~\cite{rl,kuo}.

At each step, a multilayer perceptron (MLP) receives descriptors of the unused features and a summary of the partial circuit. The policy can stop or sample an unused feature, a block family from a fixed library, a placement, and discrete rotation weights. Class probabilities are then estimated from the calibrated readout of the completed circuit.

The learned policy is compared with random construction at matched proposal budgets, including a budget of one circuit. An untrained policy and a control with permuted feature descriptors are used to assess the role of training and of matching descriptors to features. A second study tests how the policy performs on new tasks after training on a larger, more varied task set.
\section{RELATED WORK}
\noindent
\subsection{Data Encoding and Incremental Construction}
The encoding operations determine which frequencies can occur in the circuit response~\cite{schuld}, and repeated encoding can broaden the class of functions the circuit represents~\cite{perez}.

Circuit structure and rotation parameters have been optimized jointly~\cite{structure}. In Q-FLAIR, incremental gate, feature, and weight selection is performed through analytic response reconstruction~\cite{qflair}. Joint feature and encoding block selection has also been investigated through greedy search~\cite{botelho_block_search}. Here, a distribution over insertions is learned across tasks. A separate constructor with analytic reconstruction and continuous refinement is used as the greedy reference.

\subsection{Classical Policies for Quantum Design}
Reinforcement learning has been used to construct circuits for variational energy estimation and state preparation~\cite{rl,kuo}. Operator sequences have also been sampled from a classical generative model for energy minimization~\cite{gqe}.

Following the formulation of learning to optimize across instances~\cite{bengio}, each classification task is treated as an instance of circuit construction. The same network weights are used across tasks, while encoding, calibration, and proposal selection are performed per dataset. During training, complete circuits are ranked by validation loss.

\section{LEARNED CIRCUIT CONSTRUCTION}
\noindent
\subsection{Encoding Library and Readout}
An input vector $x\in[0,\pi]^{16}$ is encoded in a register initialized in $|0000\rangle$. After $t$ insertions, the circuit is represented by $U_t(x)$. Its extension is defined as
\begin{equation}\label{eq:extension}
\begin{aligned}
U_{t+1}(x)&=B_{\ell_{t+1}}(x_j\boldsymbol w_{t+1})U_t(x),\\
&\hspace{2mm}j\notin S_t.
\end{aligned}
\end{equation}
with $U_0=I$, $S_0=\emptyset$, and $S_{t+1}=S_t\cup\{j\}$. The family and placement are specified by $\ell_{t+1}$. The vector $\boldsymbol w_{t+1}$ contains the two or three rotation weights of the block, all multiplied by the same feature $x_j$ in Eq.~\ref{eq:extension}. Stage indices are omitted when discussing a single insertion. Each feature can be used at most once per circuit.

BIB6 contains six block families and 36 placements across those families (Table~\ref{tab:blocks}). Two-qubit operations are restricted to adjacent pairs on the chain $0,1,2,3$. Each two-qubit rotation counts as one logical operation before decomposition into native gates.

\begin{table*}[t]
\caption{Block families in order of application. The first rotation is anchored on $q$. In F6, $q$ is the control of CNOT and $r$ is either its control or target. Every rotation angle is multiplied by the selected feature.}
\label{tab:blocks}
\centering\small
\begin{tabular}{llll}
\toprule
Family & Operations in sequence & Weights & Placements\\
\midrule
F1 & $R_Y(q)\to R_X(q)$ & 2 & 4\\
F2 & $R_X(q)\to R_Y(q)$ & 2 & 4\\
F3 & $R_Y(q)\to R_{XX}(q,q')$ & 2 & 6\\
F4 & $R_Y(q)\to R_{YY}(q,q')$ & 2 & 6\\
F5 & $R_Y(q)\to R_Z(q)\to R_X(q)$ & 3 & 4\\
F6 & $R_Y(q)\to\mathrm{CNOT}_{q,q'}\to R_X(r)$ & 2 & 12\\
\bottomrule
\end{tabular}
\end{table*}

The readout is defined as the joint zero probability,
\begin{equation}
P_0(x)=|\langle0000|U(x)|0000\rangle|^2.
\end{equation}
A class probability is obtained by logistic calibration,
\begin{equation}\label{eq:probability}
\begin{aligned}
\widehat p_U(x)&=\sigma\!\left(a[2P_0(x)-1]+b\right),\\
\sigma(u)&=(1+e^{-u})^{-1}.
\end{aligned}
\end{equation}
The calibration parameters $a$ and $b$ are fitted only on construction examples. With $n_C$ denoting their number, the objective is defined by
\begin{equation}\label{eq:cal}
\mathcal J(U)=\min_{a,b}\left\{\operatorname{BCE}_{C}(y,\widehat p_U)+\frac{a^2}{2n_C}\right\}.
\end{equation}
Regularization is applied to the slope, with an unpenalized intercept and the calibration setting $C_{\mathrm{cal}}=1$. Binary cross entropy (BCE) is computed as the mean negative Bernoulli log likelihood. A probability equal to the construction prevalence is used for the empty circuit.

The block library is defined before policy training. Local rotations and interactions between neighboring qubits are included, with two or three operations per insertion. Blocks that prepare different states are retained even if they yield the same current $P_0$. For matching angles and the same ordered pair $(q,q')$, F6 with its final $R_X$ on the control satisfies $B_{\mathrm{F6}}=\mathrm{CNOT}_{q,q'}B_{\mathrm{F3}}$. The two blocks give the same immediate $P_0$ because $\langle 0000|\mathrm{CNOT}_{q,q'}=\langle 0000|$, but the resulting states can differ and a subsequent block can distinguish them through the readout. Both alternatives are retained in the library, and the policy samples each insertion without lookahead.

\subsection{Feature Descriptors and Circuit Context}
Twelve descriptors are computed per unused feature from construction examples. The MLP receives these descriptors without feature indices (Table~\ref{tab:descriptors}). Dependence on the current prediction is represented through residual correlations and correlation with $2P_0-1$.

\begin{table*}[t]
\caption{Policy inputs. The circuit context is shared across unused features.}
\label{tab:descriptors}
\centering\small
\begin{tabular}{p{.17\textwidth}p{.70\textwidth}r}
\toprule
Group & Quantities & Size\\
\midrule
Statistics & Mean and standard deviation divided by $\pi$; skewness & 3\\
Class relation & $\log(1+F)$, feature AUC minus $0.5$, class correlation, mutual information & 4\\
Redundancy & Maximum and mean absolute correlations with used features & 2\\
Response & Signed and absolute residual correlations; correlation with $2P_0-1$ & 3\\
Circuit context & Five progress and loss quantities; six family counts; four qubit loads; indicators for the last three blocks & 123\\
\bottomrule
\end{tabular}
\end{table*}

The five inputs that summarize progress and loss are two normalized block counts, the fractions of operations used and remaining, and the current calibrated objective. Family counts, operation loads per qubit, and indicators for the last three block placements are also included. The current circuit response is evaluated for the residual descriptors. This computation is included in use cost.

\subsection{Factored Decisions}
Each feature vector $d_j\in\mathbb R^{12}$ is mapped to a shared embedding,
\begin{equation}
\phi_j=\tanh(W_f d_j+b_f)\in\mathbb R^{32}.
\end{equation}
The embeddings are averaged over unused features. A context representation is obtained from
\begin{equation}
h=\tanh(W_h[c;\overline\phi]+b_h)\in\mathbb R^{64},
\end{equation}
where $c\in\mathbb R^{123}$ and vector concatenation is denoted by $[\,;\,]$. The stopping probability is obtained from $h$ through a sigmoid head. For continuation, a shared $96\to32\to1$ scorer with a tanh hidden layer is applied to each $[h;\phi_j]$. The pointer distribution is obtained by a softmax over unused features. The family head is supplied with $[h;\phi_j]$; a binary family indicator is also supplied to the placement head. The weight head is supplied with $[h;\phi_j]$ and a binary placement indicator. One categorical distribution is obtained per rotation.

The feature descriptors and circuit context are collected in $z=(\{d_j:j\notin S_t\},c)$. For an insertion $v=(j,f,\ell,\boldsymbol w)$, the probability is factored as
\begin{equation}\label{eq:policy}
\begin{aligned}
\pi_\theta(v\mid z)={}&[1-\pi_\theta(\mathrm{stop}\mid z)]\\
&\times\pi_\theta(j\mid z)\,\pi_\theta(f\mid j,z)\\
&\times\pi_\theta(\ell\mid f,j,z)\\
&\times\prod_{r=1}^{m_\ell}\pi_\theta(w_r\mid\ell,j,z).
\end{aligned}
\end{equation}
The family is denoted by $f$, the block type and placement by $\ell$, and the number of weights by $m_\ell$. Separate conditioning on $f$ is omitted from the weight distributions because the family is determined by $\ell$.
The weight vocabulary is fixed to
\begin{equation}
\mathcal W=\{-1,-0.5,-0.25,-0.1,0,0.1,0.25,0.5,1\}.
\end{equation}
Families with no feasible placement are masked first. Placements are then masked by the chosen family and the remaining operation budget. Construction stops if no feasible action remains within the 16-operation budget. The model has 21,483 trainable parameters.

\begin{figure}[t]
\centering
\begin{tikzpicture}[node distance=4mm,>=Stealth,
box/.style={draw,align=center,text width=5.5cm,minimum height=8mm,font=\small}]
\node[box] (data) {Construction data and partial circuit};
\node[box,below=of data] (desc) {Feature descriptors and circuit context};
\node[box,below=of desc] (mlp) {MLP: stopping or insertion sampled\\feature, block, placement, and weights};
\node[box,below=7mm of mlp] (complete) {Complete circuit proposal\\calibrated on construction data};
\node[box,below=of complete] (choice) {Lowest validation BCE\\among complete proposals};
\draw[->] (data)--(desc);\draw[->] (desc)--(mlp);
\draw[->] (mlp.west)--++(-5mm,0)|-node[pos=.25,left,align=center,font=\small]{block\\applied}(data.west);
\draw[->] (mlp)--node[right,font=\small]{stop}(complete);
\draw[->] (complete)--(choice);
\end{tikzpicture}
\caption{Proposal construction and selection. A separate evaluation sample is used only after a proposal has been chosen.}
\label{fig:flow}
\end{figure}
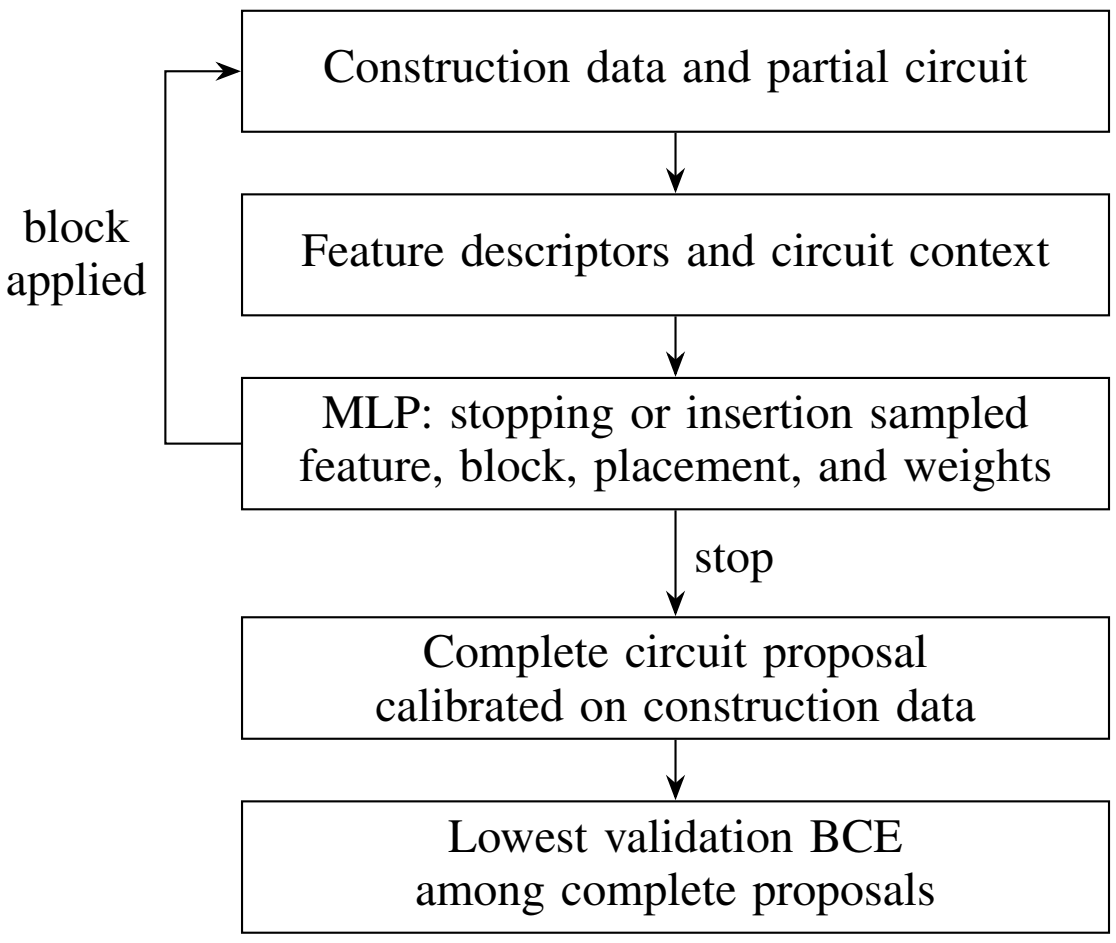

Only the sampled insertion is applied at each step, and earlier weights are kept fixed. Each episode produces one proposal, which can be an empty circuit if the policy stops immediately. Circuit updates and completed proposal scoring are illustrated in Figure~\ref{fig:flow}.

\section{EXPERIMENTAL DESIGN}
\noindent
\subsection{Episodes and Checkpoint Choice}
A task is defined by a generating law and independent construction, validation, diagnostic, and evaluation samples. Samples of $110$, $56$, $5{,}000$, and $5{,}000$ examples are drawn and denoted by $C$, $V$, $D$, and $A$, respectively. Encoding and calibration are fitted on $C$. Validation loss on $V$ determines episode rewards and proposal rankings. The diagnostic sample $D$ is used to compare predictions with the known generating law.

An episode reward is computed as
\begin{equation}
R(U)=\operatorname{BCE}_{V}(y,p_{\mathrm{const}})-\operatorname{BCE}_{V}(y,\widehat p_U).
\end{equation}
Thirty two episodes are sampled per training task at each iteration. The seven episodes with the highest rewards are retained for each task. Their mean negative log probability is minimized with 30 Adam updates at a learning rate of $10^{-3}$. Twenty iterations are performed, with the architecture and update settings held fixed.

Three policies are trained from separate initializations. Checkpoints from iterations zero through twenty are compared on separate selection tasks. Sixteen proposals are sampled per selection task, and a circuit is chosen by its validation BCE. Checkpoints are ranked by mean gain on the $A$ samples of the selection tasks, with earlier iterations preferred on ties. The $A$ samples of the final test tasks are kept separate from all samples used for checkpoint selection.

Checkpoints, implementation, and rule files are hashed before test tasks are generated. Construction labels can still be used for descriptors and calibration during testing. Neural weights are kept frozen. A circuit is selected by validation loss and then scored on the held-out evaluation sample.

\subsection{Synthetic Classification Laws}
Sixteen variables are generated per example. For a raw variable $z$, the teacher circuit is supplied with
\begin{equation}
\vartheta(z)=\pi\operatorname{clip}((z+2.5)/5,0,1).
\end{equation}
A teacher is sampled from BIB6. Its response $s(x)=2P_0^{\mathrm{teacher}}(x)-1$ is standardized using an independent reference sample of 20,000 examples. Labels are sampled from
\begin{equation}
y\mid x\sim\operatorname{Bernoulli}(\sigma(\beta_0+\gamma\widetilde s(x))).
\end{equation}
The intercept is chosen for reference prevalence $0.27$. A constant law is obtained at $\gamma=0$. Sampling variation is retained in both diagnostic and evaluation estimates.

The student encoding is fitted separately. Standardization and scaling to $[0,\pi]$ are fitted only on construction examples, with clipping elsewhere. The separate preprocessing and penalized calibration can shift the optimal parameters for the student. A diagnostic reference is calculated from the planted structure with a weight scale chosen on construction data. This reference measures performance for the planted structure under the student preprocessing and calibration.

\subsection{Study A: Proposal Quality and Descriptor Controls}
The first policy was trained on thirty six tasks and selected on twelve tasks. Three signal settings, $\gamma\in\{0,0.5,1.5\}$, were crossed with small and large teacher weights. Absolute weights were drawn from $[0.1,0.3]$ or $[0.6,1]$. Two teacher blocks and Gaussian inputs with correlation $0.3^{|i-j|}$ were used, with feature order permuted per task.

An acceptance rule was introduced after the initial test. Checkpoint weights were kept frozen, and the margin was chosen using only the original thirty six training and twelve checkpoint selection tasks. A fresh test was then generated with twenty four tasks: sixteen with signal and eight null tasks. The development sequence is discussed under limitations.

For $B$ complete proposals, acceptance was defined by
\begin{equation}
\operatorname{BCE}_{V}(y,p_{\mathrm{const}})-\min_{1\leq k\leq B}\operatorname{BCE}_{V}(y,\widehat p_{U_k})>\tau.
\end{equation}
The proposal index is denoted by $k$, the proposal budget by $B$, and the acceptance margin by $\tau$. The selected circuit was replaced by the construction prevalence predictor otherwise. The margin was frozen at $\tau=0.01$ before the new test. The same rule was applied to learned and comparison proposals. At $B=1$, only acceptance of the scored circuit or replacement by the prevalence predictor is considered.

Random, untrained, descriptor permutation, small weight, and constant controls were included. Descriptor rows were permuted among unused features at each decision in the permutation control. The permutation changed which descriptors were associated with each feature while preserving the shared circuit context. For random proposals, a stop probability of $1/4$ and uniform choices among valid features, families, placements, and tokens were used. Small weight proposals were restricted to $\{-0.1,0,0.1\}$.

A classical predictor was fitted to episode summaries using only empty circuit descriptors. Sixty four random proposals were scored, and the sixteen with the highest predicted rewards were executed. At most five blocks were constructed by the greedy reference within the operation limit; its search effort was tracked separately from proposal counts.

\subsection{Study B: Training Diversity and Transfer}
A second policy was trained on 108 tasks and selected on thirty six tasks. Gaussian copulas were used with normal, standardized Student $t$ with three degrees of freedom, and standardized lognormal marginals. Independent inputs and correlations $0.3^{|i-j|}$ or $0.7^{|i-j|}$ were included. Signal settings $\{0,0.5,1,1.5\}$ and one or two teacher blocks were used. Small, large, and mixed weight ranges were sampled.

Thirty six new tasks were used for evaluation within training conditions (ID). Sixty tasks were reserved for prescribed changes (OOD), with twelve per group. Uniform or bimodal marginals, correlation within groups of variables, signal intensity $\gamma=2.5$, three teacher blocks, and combined changes were evaluated. Nine null tasks were included in ID and twelve in OOD. All teachers were sampled from BIB6. For the intensity shift, $\gamma=2.5$ is assigned to all twelve tasks, so the group mean is calculated over signal tasks only.

The earlier policy was used as a frozen reference. The second policy was trained on more tasks with greater variation using the same architecture, descriptors, and training procedure. Iteration eighteen was selected independently for all three new policies. In the primary analysis, the lowest validation BCE proposal was retained without an acceptance margin. The frozen rule $\tau=0.01$ was assessed separately, without adjustment.

\subsection{Metrics and Uncertainty}
For policy $M$ and reference $R$, paired gain is defined as
\begin{equation}
G(M,R)=\operatorname{BCE}_{A}(R)-\operatorname{BCE}_{A}(M).
\end{equation}
A positive gain means that $M$ has lower evaluation BCE. Results from the three seeds are averaged within each task before aggregation. Confidence intervals are computed from 2,000 paired bootstrap samples of tasks. Tasks are used as the resampling units, with examples and seeds grouped within them.

Six operational criteria were specified for Study A. Positive intervals were required against random and untrained proposals (C1), descriptor permutation (C2), constant and small weight controls (C3), and one random proposal when $B=1$ (C4). A lower interval bound of at least $-0.01$ was required against the constant on null tasks (C5). Positive C1 gains were required for at least two seeds (C6). The criteria are applied to aggregate paired comparisons across tasks.

For Study B, positive intervals were required against the earlier policy in ID and OOD and against random proposals in both groups. The same null tolerance was retained. Greedy comparisons were reported descriptively. Pointwise intervals are calculated conditional on the trained checkpoints and sampled task groups. The null tolerance applies to the mean paired gain across tasks.

\section{RESULTS}
\noindent
\subsection{Proposal Quality in Study A}
The policy was assessed with frozen weights and the acceptance rule defined above. On the 16 tasks with signal, mean evaluation BCE was $0.5459$ for the learned policy, $0.5705$ for random construction, $0.5698$ for the descriptor permutation control, and $0.5863$ for the constant predictor. The first three methods each generated 16 complete proposals per task.

\begin{table*}[t]
\caption{Study A: positive paired BCE reductions on sixteen tasks with signal. The same acceptance rule was used. Lower BCE for the policy is indicated by positive gains.}
\label{tab:A}
\centering\small
\begin{tabular}{lrr}
\toprule
Comparison & Gain & 95\% interval\\
\midrule
Policy 16 versus random 16 & 0.0246 & $[0.0092,0.0433]$\\
Policy 16 versus untrained 16 & 0.0233 & $[0.0111,0.0358]$\\
Policy 16 versus descriptor permutation 16 & 0.0239 & $[0.0098,0.0399]$\\
Policy 16 versus constant & 0.0404 & $[0.0187,0.0634]$\\
Policy 16 versus small weight 16 & 0.0397 & $[0.0184,0.0626]$\\
Policy 16 versus static predictor 16 & 0.0211 & $[0.0080,0.0367]$\\
Policy 1 versus random 1 & 0.0193 & $[0.0050,0.0368]$\\
\bottomrule
\end{tabular}
\end{table*}

The trained policy also had lower BCE than the untrained and descriptor permutation controls, with both paired confidence intervals above zero (Table~\ref{tab:A}).

With one proposal, mean BCE was $0.5855$ for random construction and $0.5662$ for the trained policy, a paired reduction of $0.0193$ (95\% CI $[0.0050,0.0368]$). At $B=1$, each method scores a single circuit on validation data and falls back to the constant predictor if the circuit fails the acceptance rule. The reported gain therefore includes the effect of this selection between the circuit and the constant predictor.

All six criteria were met in this fresh test. Positive C1 gains were obtained for all three seeds, and the prescribed tolerance was met for average loss on the eight null tasks. The largest gains were obtained at moderate signal.

\subsection{Broader Training Variation in Study B}
With 16 proposals per task, the policy trained on the larger and more varied task set reduced evaluation BCE relative to the earlier policy by $0.0052$ within training conditions (ID) and by $0.0065$ under the prescribed shifts (OOD). The gains over random construction were larger in both groups, at $0.0171$ and $0.0325$, respectively. The 95\% paired bootstrap intervals excluded zero for all four comparisons (Table~\ref{tab:B}).

\begin{table*}[t]
\caption{Study B: BCE reductions for broader training. Thirty six tasks were evaluated in ID and sixty in OOD, including null tasks. The primary analysis is reported without the acceptance margin.}
\label{tab:B}
\centering\small
\begin{tabular}{llrr}
\toprule
Tasks & Reference & Gain & 95\% interval\\
\midrule
ID & Earlier policy, $B=16$ & 0.0052 & $[0.0021,0.0085]$\\
ID & Random, $B=16$ & 0.0171 & $[0.0082,0.0274]$\\
ID & Greedy constructor & 0.0227 & $[0.0114,0.0341]$\\
OOD & Earlier policy, $B=16$ & 0.0065 & $[0.0029,0.0106]$\\
OOD & Random, $B=16$ & 0.0325 & $[0.0200,0.0466]$\\
OOD & Greedy constructor & 0.0223 & $[0.0136,0.0305]$\\
\bottomrule
\end{tabular}
\end{table*}

Similar aggregate gains over the constant were obtained across the three initializations with shared training tasks (Table~\ref{tab:seeds}).

\begin{table}[t]
\caption{Study B: gains over the constant by training seed, with sixteen proposals.}
\label{tab:seeds}
\centering\small
\begin{tabular}{lrr}
\toprule
Seed & ID gain & OOD gain\\
\midrule
0 & 0.0284 & 0.0502\\
1 & 0.0256 & 0.0538\\
2 & 0.0254 & 0.0513\\
\bottomrule
\end{tabular}
\end{table}

With one proposal, the reduction relative to random construction was $0.0164$ (95\% CI $[0.0076,0.0261]$) in ID and $0.0309$ ($[0.0204,0.0423]$) in OOD. Against the earlier policy, a reduction of $0.0107$ was obtained in OOD ($[0.0040,0.0180]$).

All four operational criteria for Study B were met. The null criterion was met in the pooled analysis of the 21 null tasks.

\subsection{Proposal Counts and Cost}
A complete circuit is counted as one proposal. Several block applications, intermediate state evaluations for descriptors, and calibrations may be performed during construction and scoring. These quantities were counted separately. The original policy training was recorded at approximately $2.27$ CPU h. Its frozen weights were reused in the acceptance study. In Study A, about $64.0$ state evaluations for descriptors and $48.0$ block applications on each of the construction and validation samples were performed for sixteen learned proposals. Mean CPU times of $1.096$ s for the policy, $0.032$ s for random proposals, and $25.5$ s for the greedy constructor were measured. About $0.998$ s of policy time was used for descriptors.

\begin{table*}[t]
\caption{Study B: mean use cost per task. CPU times were measured in classical simulation.}
\label{tab:cost}
\centering\small
\begin{tabular}{p{.25\textwidth}rrrr}
\toprule
Method & Proposals & \shortstack{Descriptor\\states} & \shortstack{Descriptor\\CPU (s)} & \shortstack{Total\\CPU (s)}\\
\midrule
New policy, $B=1$ & 1 & 4.3 & 0.124 & 0.134\\
New policy, $B=16$ & 16 & 68.0 & 1.988 & 2.199\\
Earlier policy, $B=16$ & 16 & 59.5 & 1.752 & 1.942\\
Random, $B=16$ & 16 & 0 & 0 & 0.074\\
Greedy constructor & 1 & --- & --- & 45.257\\
\bottomrule
\end{tabular}
\end{table*}

In Study B, the learned policy took less CPU time per task than the greedy constructor and more than random construction (Table~\ref{tab:cost}). Computing descriptors, which requires simulating the current circuit response, accounted for approximately $90\%$ of the policy's CPU time. A single circuit is returned after internal search by the greedy method. In Study B, averages of 1,800 tensor queries and 11,200 reconstructed candidate evaluations were recorded per task. Reconstruction work is counted separately from direct simulator block applications.

For the completed parallel training run in Study B, $34{,}713$ CPU s were recorded across three seeds. Execution was performed on the QFlex server with an AMD Threadripper PRO 5955WX processor and 128 GB of RAM. A total of $40{,}669$ CPU s was recorded for the completed execution, including training, testing, and checks. An earlier run interrupted during development is excluded.

\section{DISCUSSION}
\noindent
The comparisons with the untrained policy and permuted descriptors suggest that both training and the association between features and their descriptors contribute to proposal quality. In Study A, the gain over random construction at $B=1$ was measured after both methods applied the same validation-based acceptance rule to a single proposal. In Study B, the primary comparison at $B=1$ used the single proposal without an acceptance margin.

The second policy achieved lower mean BCE under the shifts tested in Study B. Because the training set grew in both size and diversity, the experiment does not isolate their individual effects.

\subsection{Limitations and Future Work}
All teacher circuits were drawn from BIB6, so the transfer results apply to the shifts studied within that library. Training set size and diversity increased together. Transfer to independently defined tasks and the effect of training diversity can be assessed with training sets of matched size.

Descriptor computation accounted for most of the policy's runtime. The greedy constructor used continuous refinement and analytic reconstruction, and all timings were measured in ideal simulation. Comparisons under matched computational budgets and device-level measurements would help establish how these costs change in practice.

The acceptance rule was fixed on development tasks before the fresh Study A test. The null criterion was met on the fresh Study A tasks and in the pooled analysis of Study B. The reported confidence intervals are conditional on the selected checkpoints.

\section{CONCLUSION}
\noindent
On synthetic tasks with signal, the learned construction policy reduced BCE relative to random construction by $0.0246$ with 16 proposals and by $0.0193$ with one. At matched proposal budgets, the trained policy also achieved lower loss than the untrained policy and the control with permuted descriptors. Training on a larger and more varied task set improved average performance under the prescribed shifts within BIB6. In all experiments, class probabilities were obtained from the calibrated circuit readout.

% Funding and competing interest declarations must be confirmed by the authors.

\section*{ACKNOWLEDGMENTS}
A generative AI tool was used for language editing, LaTeX formatting, and diagram layout.

\bibliographystyle{apalike}
{\small\bibliography{references}}
\end{document}